\documentclass[11pt]{article}

\usepackage[margin=1.1in]{geometry}
\usepackage{amsmath, amssymb, amsthm}
\usepackage{hyperref}
\usepackage{enumerate}
\usepackage[capitalize, noabbrev]{cleveref}

\usepackage{mathtools}
\usepackage{tikz}
\usepackage{booktabs}
\usepackage{placeins}
\usepackage{blkarray}

\hypersetup{
  colorlinks=true,
  linkcolor=black,
  citecolor=black,
  urlcolor=blue
}

\newtheorem{theorem}{Theorem}[section]
\newtheorem{lemma}[theorem]{Lemma}
\newtheorem{proposition}[theorem]{Proposition}
\newtheorem{corollary}[theorem]{Corollary}
\theoremstyle{definition}
\newtheorem{definition}[theorem]{Definition}
\theoremstyle{remark}

\DeclareMathOperator{\low}{low}

\DeclareMathOperator{\hop}{hop}

\DeclareMathOperator{\filt}{filt}

\newcommand{\R}{\mathbb{R}}

\newcommand{\tc}{\operatorname{tc}}
\newcommand{\RNG}{\operatorname{RNG}}

\newcommand{\Gab}{\operatorname{Gab}}

\definecolor{cSub}{HTML}{0072B2}
\definecolor{cMax}{HTML}{D55E00}
\definecolor{cTree}{HTML}{009E73}
\definecolor{cAct}{HTML}{AA4499}
\definecolor{cGrey}{HTML}{8A8A8A}

\title{Boundary versus Coboundary Reduction:\\ Geometry and Complexity}
\author{Nello Blaser \and Thobias Kvalvik H\o ivik \and Erlend Raa V{\aa}gset}
\date{}

\begin{document}
\maketitle

\begin{abstract}
Coboundary reduction with clearing and apparent pairs
often outperforms standard boundary reduction in practice,
although both compute the same persistence barcode.
We investigate how geometry constrains reduction cost
for degree-one persistence of dense Vietoris--Rips and
\v{C}ech filtrations on $m$ points in Euclidean space
with distinct pairwise distances.
For Rips filtrations, the edges in the relative
neighborhood graph but not in the minimum spanning tree
are precisely those carrying modified boundary pivots
and indexing surviving coboundary columns.
The sparsity of this graph yields reduction
cost bounds of $O_d(m^6)$ for boundary reduction and
$O_d(m^5)$ for coboundary reduction in fixed dimension
$d$, ruling out the $\Theta(m^7)$ boundary worst case
of arbitrary clique filtrations.
The Gabriel graph gives the same bounds for planar
\v{C}ech filtrations.
We complement these upper bounds with tight bounds
for two simple point configurations.
On a line, every boundary pivot remains unmodified
and no degree-one interval has positive length.
Nevertheless, boundary reduction can require
$\Theta(m^4)$ additions, while coboundary reduction
requires none.
On perturbed regular polygons, reducing the only
surviving coboundary column requires $\Theta(m^2)$
additions independently of simplex-wise refinement.
Under suitable ordering conventions, both constructions
yield reduction costs of $\Theta(m^4)$ for
boundary reduction and $\Theta(m^3)$ for coboundary
reduction.


\end{abstract}
\section{Introduction}\label{sec:intro}

\textbf{A computational asymmetry.}
Algorithms for persistent cohomology often
outperform those for persistent homology in practice,
particularly for Vietoris--Rips
filtrations~\cite{desilva2011dualities,otter2017,bauer2021ripser},
even though both compute the same persistence barcode.
Algebraic duality explains why their answers
agree, but not why their computational costs
differ.
More broadly, persistence reduction is often
far cheaper in practice than its cubic worst-case
bound in the number of simplices
suggests~\cite{morozov2005,bauer2024sparse}.
This bound does not account for constraints
imposed by geometry.
In Vietoris--Rips and \v{C}ech filtrations,
distances and intersections of balls constrain
the simplex order and hence the sequence of
column additions.
The order also affects which columns can avoid
explicit reduction through clearing and apparent
pairs, two shortcuts used in Ripser's coboundary
algorithm~\cite{chen2011persistent,bauer2021ripser}.

\textbf{Geometric redundancy.}
Geometry can help identify sets of simplices
that may be discarded while preserving persistence
in a given degree.
For the path metric on the vertices of a weighted
tree, apparent pairs induce collapses of Rips
complexes onto subforests under a suitable
simplex order~\cite{bauerroll2022}.
For $m$ Euclidean points in fixed dimension $d$,
the reduced Vietoris--Rips filtration retains all
vertices and edges but only $O_d(m^2)$ of the
$\Theta(m^3)$ triangles, without changing the
degree-one persistence barcode~\cite{koyama2026}.

\textbf{Reduction on dense filtrations.}
We study how geometry affects the number
and cost of reduction operations on the original
dense filtrations.
We focus on degree-one persistence of Euclidean
Rips and \v{C}ech filtrations on $m$ points with
distinct pairwise distances.
The boundary matrix has $\binom{m}{3}$ triangles
as columns and $\binom{m}{2}$ edges as rows,
and the coboundary matrix vice versa.
We compare standard boundary reduction with
coboundary reduction using clearing and apparent
pairs.
Since columns grow during reduction,
we charge additions by the number of nonzero
entries in their source columns.
For coboundary reduction, we also count the
triangle examinations needed to detect apparent
pairs and locate their pivots.

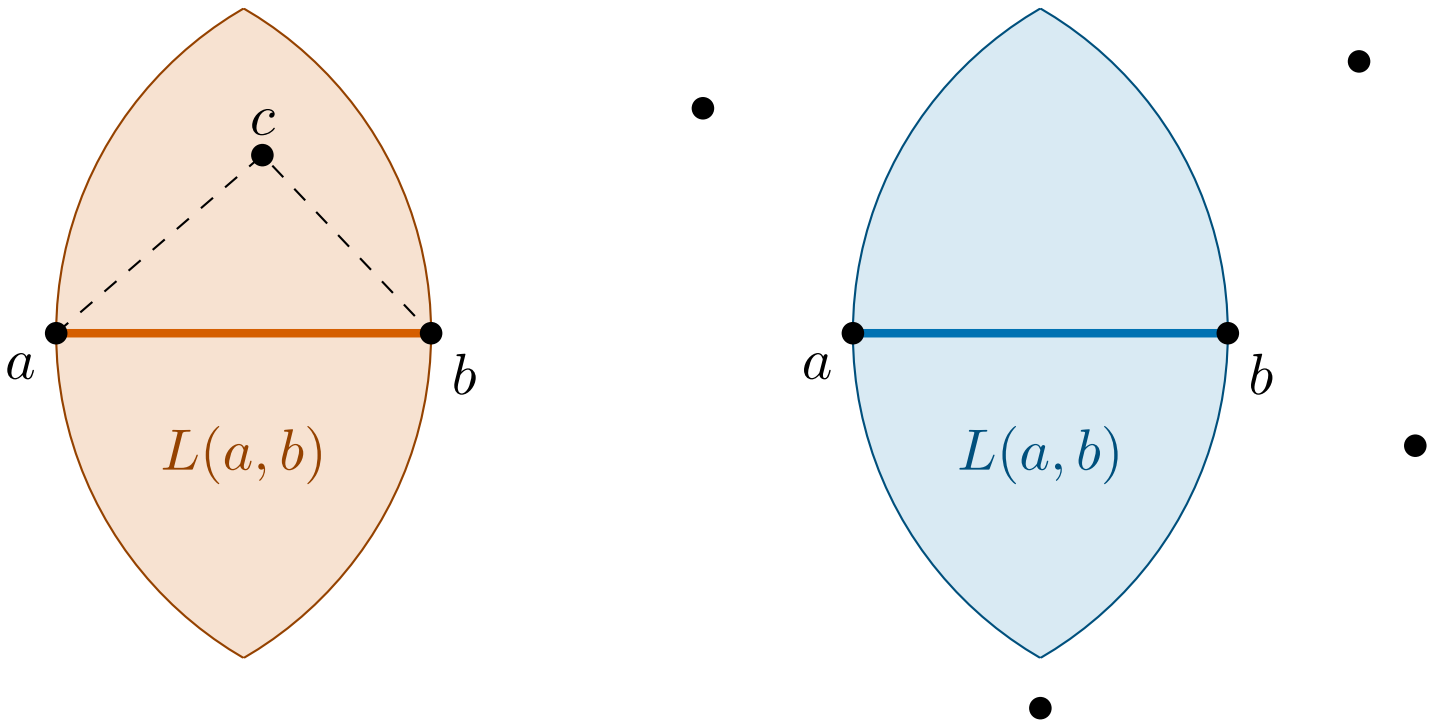
\begin{figure}[ht!]
\centering
\begin{tikzpicture}[x=0.62cm,y=0.62cm,
  pt/.style={circle,fill,inner sep=1.5pt}]
\begin{scope}[shift={(0,0)}]
  \begin{scope}\clip (0,0) circle (4); \fill[cMax!18] (4,0) circle (4);\end{scope}
  \begin{scope}\clip (4,0) circle (4); \draw[cMax!70!black, thin] (0,0) circle (4);\end{scope}
  \begin{scope}\clip (0,0) circle (4); \draw[cMax!70!black, thin] (4,0) circle (4);\end{scope}
  \draw[line width=1.6pt, cMax] (0,0) -- (4,0);
  \draw[dashed] (0,0) -- (2.2,1.9) -- (4,0);
  \node[pt] at (0,0) {};
  \node[pt] at (4,0) {};
  \node[pt] at (2.2,1.9) {};
  \node[below left] at (0,0) {$a$};
  \node[below right] at (4,0) {$b$};
  \node[above] at (2.2,1.9) {$c$};
  \node[cMax!70!black] at (2,-1.3) {$L(a,b)$};
  \node[font=\scriptsize, align=center, text width=4.2cm] at (2,-5.2)
    {\textbf{(a)} A point $c$ lies in the lune:\\
     $ab$ is the longest edge of $abc$};
\end{scope}
\begin{scope}[shift={(8.5,0)}]
  \begin{scope}\clip (0,0) circle (4); \fill[cSub!15] (4,0) circle (4);\end{scope}
  \begin{scope}\clip (4,0) circle (4); \draw[cSub!70!black, thin] (0,0) circle (4);\end{scope}
  \begin{scope}\clip (0,0) circle (4); \draw[cSub!70!black, thin] (4,0) circle (4);\end{scope}
  \draw[line width=1.6pt, cSub] (0,0) -- (4,0);
  \node[pt] at (0,0) {};
  \node[pt] at (4,0) {};
  \node[pt] at (-1.6,2.4) {};
  \node[pt] at (5.4,2.9) {};
  \node[pt] at (2,-4.0) {};
  \node[pt] at (6.0,-1.2) {};
  \node[below left] at (0,0) {$a$};
  \node[below right] at (4,0) {$b$};
  \node[cSub!70!black] at (2,-1.3) {$L(a,b)$};
  \node[font=\scriptsize, align=center, text width=4.2cm] at (2,-5.2)
    {\textbf{(b)} No input point in the lune:\\
     $ab\in\RNG(P)$};
\end{scope}
\end{tikzpicture}
\caption{\textbf{The lune distinction.}
The shaded region is the lune $L(a,b)$.
\textbf{(a)} If an input point $c$ lies in the
lune, then $ab$ is the longest edge of $abc$.
In a Rips filtration, the first triangle containing
$ab$ in the simplex order gives an unmodified boundary
pivot and forms an apparent pair with $ab$.
\textbf{(b)} If the lune contains no input
point, then $ab$ belongs to the relative
neighborhood graph.}
\label{fig:dichotomy}
\end{figure}

\textbf{The longest-edge distinction.}
In a Rips filtration, a triangle enters at the
same scale as its longest edge.
If an edge $ab$ is the longest edge of some
triangle, it is also the longest edge of the
first triangle containing $ab$.
The boundary column of this triangle requires
no additions, and the triangle forms an apparent
pair with $ab$.
For an edge $ab$, the \emph{lune} $L(a,b)$ is the
intersection of the open balls of radius $|ab|$
centered at $a$ and $b$.
An edge is the longest edge of some triangle
exactly when its lune contains an input point.
The remaining edges form the relative neighborhood
graph (\cref{fig:dichotomy}).

\subsection{Contributions}

\begin{enumerate}

\item \textbf{One geometric graph, two reductions.}
In boundary reduction, only modified (secondary)
pivots can have more than three nonzero entries,
a distinction used to bound reduction
cost~\cite{giunti2025expected}.
In coboundary reduction, only columns surviving
clearing and apparent-pair elimination require
explicit reduction.
For Euclidean Rips filtrations, we show that
the edges carrying these pivots are exactly
those indexing these columns: the edges of the
relative neighborhood graph outside the minimum
spanning tree.
These are also the birth edges of non-apparent
degree-one persistence pairs, as characterized
by Koyama et al.~\cite{koyama2026}.
For \v{C}ech filtrations, the edges carrying
secondary boundary pivots are a subset of those
indexing surviving coboundary columns, which
in turn lie among the edges of the Gabriel graph
outside the minimum spanning tree
(\cref{thm:onegraph}).

\item \textbf{Geometry constrains worst-case complexity.}
Since the relative neighborhood graph has
$O_d(m)$ edges in fixed dimension $d$ and the
Gabriel graph has $O(m)$ edges in the plane,
both edge sets have linear size in the
respective settings.
Counting additions of unmodified and modified
pivots separately, and using that each pivot
can be added at most once per column reduction,
we obtain reduction cost bounds of
$O_d(m^6)$ for standard boundary reduction and
$O_d(m^5)$ for coboundary reduction with clearing and apparent pairs
(\cref{thm:wpivot-dim,thm:cohom-cost}).
Giunti et al.~\cite{giunti2025expected} asked
whether their $\Theta(m^7)$ boundary worst case
for clique filtrations can occur for geometric
filtrations.
We exclude this cost for planar \v{C}ech
filtrations and show that attaining
$\Omega(m^7)$ boundary cost for Euclidean
Rips filtrations requires $d=\Omega(\log m)$.

\item \textbf{A cost separation on the line.}
On a line, Rips and \v{C}ech filtrations coincide
and have no positive-length degree-one intervals.
The relative neighborhood graph is the minimum
spanning tree, so there are no secondary boundary
pivots or surviving coboundary columns.
Nevertheless, standard boundary reduction can
require $\Theta(m^4)$ additions of unmodified
pivots when reducing triangle columns to zero.
This is a tight worst-case bound over collinear
point sets and simplex-wise refinements,
attained by small generic perturbations of equally
spaced points under lexicographic refinement.
Coboundary reduction performs no additions;
with spatial vertex labeling, its apparent-pair
tests examine exactly $\binom{m}{3}$ triangle
cofacets.
Since each boundary addition has weight three,
the construction gives a $\Theta(m)$ separation
in reduction cost (\cref{thm:line-sep}).

\item \textbf{Quadratically many additions for one column.}
For sufficiently small perturbations of regular
$m$-gons with odd $m$, both Rips and \v{C}ech
filtrations have exactly one positive-length
degree-one interval, one secondary boundary pivot,
and one surviving coboundary column.
In each filtration, the first $\Theta(m^2)$
additions to the surviving coboundary column
are independent of refinement:
the algorithm adds, in filtration order, the
coboundaries of edges whose short circular arcs
contain a fixed point on the circumscribed circle.
There are only $O(m^2)$ available pivots, each
used at most once and of weight $m-2$, giving
$\Theta(m^2)$ additions at reduction
cost $\Theta(m^3)$.
Under a suitable simplex-wise refinement,
standard boundary reduction performs
$\Theta(m^4)$ additions at cost $\Theta(m^4)$.
The resulting separation is $\Theta(m^2)$ in
the number of additions and $\Theta(m)$ in
cost (\cref{thm:polygon-sep,tab:results}).

\end{enumerate}

\begin{table}[!htbp]
\centering
\small
\renewcommand{\arraystretch}{1.15}
\setlength{\tabcolsep}{5pt}
\begin{tabular}{@{}lllll@{}}
\toprule
 & \multicolumn{2}{c}{Rips}
 & \multicolumn{2}{c}{\v{C}ech} \\
\cmidrule(lr){2-3}\cmidrule(lr){4-5}
Input & Boundary & Coboundary
      & Boundary & Coboundary \\
\midrule
Collinear points
 & $\Theta(m^4)$ & $\Theta(m^3)$
 & $\Theta(m^4)$ & $\Theta(m^3)$ \\
Perturbed polygons
 & $\Theta(m^4)$ & $\Theta(m^3)$
 & $\Theta(m^4)$ & $\Theta(m^3)$ \\
General planar points
 & $O(m^6)$ & $O(m^5)$
 & $O(m^6)$ & $O(m^5)$ \\
Points in $\R^d$, $d\ge3$
 & $O_d(m^6)$ & $O_d(m^5)$
 & $O(m^7)$ & $O(m^7)$ \\
\bottomrule
\end{tabular}
\caption{\textbf{Reduction costs
for degree-one persistence.}
Costs count weighted column additions and,
for coboundary reduction, triangle cofacet
examinations.
For spatially labeled collinear points,
the entries are tight worst-case bounds,
with the boundary bound attained under
lexicographic refinement.
For the perturbed regular polygons of
\cref{sec:polygon}, the boundary entries give
the cost under wedge refinement, whereas the
coboundary entries hold under every
simplex-wise refinement.
The last two rows give general upper bounds.}
\label{tab:results}
\end{table}
\FloatBarrier

\textbf{Organization.}
\Cref{sec:prelim} introduces the two algorithms
and their cost model.
\Cref{sec:general,sec:cohom} establish the
geometric structure of reductions and derive
general complexity bounds.
\Cref{sec:line,sec:polygon} analyze the line
and polygon constructions.
We conclude with open problems in
\cref{sec:open}.
\Cref{app:realize} shows that every strict
edge order on $m$ vertices is realizable
by Euclidean distances in $\R^{m-1}$.

\section{Preliminaries and reduction algorithms}
\label{sec:prelim}

\textbf{Geometric filtrations.}
Let $P\subset\R^d$ be a set of $m$ points
with distinct pairwise distances.
In the Vietoris--Rips filtration, the
\emph{filtration value} $\filt(\sigma)$ of a
simplex $\sigma$ is half its diameter;
in the \v{C}ech filtration, it is the radius
of the smallest enclosing ball of its vertices.
At scale $\varepsilon\geq 0$, the corresponding
complex consists of all simplices of filtration
value at most $\varepsilon$.
Both filtrations assign each edge half its
length and thus induce the same edge order,
but their triangle orders may differ.
We consider \emph{dense} filtrations, in which
all simplices on $P$ eventually appear, giving
$n_1=\binom{m}{2}$ edges and
$n_2=\binom{m}{3}$ triangles.

\textbf{Simplex-wise orders.}
Edge filtration values are distinct, but
triangle filtration values need not be.
We therefore fix a \emph{simplex-wise refinement}
$\prec$ of each filtration: a total order
by nondecreasing filtration value, with
faces preceding their cofaces.
We call earlier simplices \emph{older} and
later simplices \emph{younger}.
Independently of $\prec$, we fix a vertex
labeling $P=\{p_0,\ldots,p_{m-1}\}$ for
enumerating triangle cofacets.
Our general bounds hold for arbitrary
refinements and labelings; we specify
additional ordering assumptions where needed.

\textbf{Boundary and coboundary matrices.}
We work over $\mathbb F_2$, identifying
simplices with their corresponding basis
chains or cochains.
The boundary matrix $\partial_2$ has triangles
as columns and edges as rows; an entry is $1$
if the edge belongs to the triangle and $0$
otherwise.
The coboundary matrix $\delta^1=\partial_2^\top$
has edges as columns and triangles as rows.
In the full complex,
$\partial_2(abc)=ab+ac+bc$ and
$\delta^1(ab)=\sum_{c\in P\setminus\{a,b\}}abc$.

\subsection{Reduction algorithms}
\label{ssec:algorithms}

\begin{definition}[Standard column reduction]
\label{def:reduction}
Process the columns of a matrix from left
to right.
For a nonzero column $c$, let $\low(c)$
be the largest row index with a nonzero entry.
While $c$ is nonzero and a previously reduced
nonzero column $c'$ has the same low, replace
$c$ by $c+c'$.
Each addition strictly decreases the low
or makes the column zero.
A nonzero reduced column is called a
\emph{pivot column}.
\end{definition}

\textbf{Boundary and coboundary reduction.}
In boundary reduction, the rows and columns
of $\partial_2$ are in increasing simplex-wise
order; in coboundary reduction, both orders
are reversed in $\delta^1$.
We also use $\low(c)$ to denote the simplex
indexing that row.
Each pivot column pairs its indexing simplex
with its low.
By persistence duality~\cite{desilva2011dualities},
the two standard reductions yield the same
edge--triangle pairs, with the edge recording
the birth and the triangle the death of a
degree-one class in the simplex-wise filtration.
We use standard boundary reduction, but equip
coboundary reduction with clearing and
apparent pairs.

\textbf{Clearing.}
An edge is \emph{negative} if its endpoints
lie in different connected components formed
by older edges, and \emph{positive} otherwise.
In the simplex-wise filtration, negative edges
kill degree-zero classes and positive edges
create degree-one classes.
The $m-1$ negative edges form the minimum
spanning tree and can be identified by
union--find.
Their coboundary columns reduce to zero
and are skipped by clearing~\cite{bauer2014phat}.

\textbf{Apparent pairs.}
An edge $\tau$ and a triangle $\sigma$ form
an \emph{apparent pair}~\cite{bauer2021ripser}
if $\tau$ is the youngest edge of $\sigma$
and $\sigma$ is the oldest triangle containing
$\tau$.
In coboundary reduction, $\sigma$ is then
the low of $\delta^1\tau$ and occurs in no
previously processed original column.
Thus $\delta^1\tau$ needs no reduction but
remains available as an unmodified pivot.
The columns of positive edges that form no
apparent pair are called \emph{surviving columns};
only these require explicit reduction.

\textbf{Apparent-pair detection.}
For each positive edge, we examine its triangle
cofacets in decreasing order of the third
vertex's label, stopping at the first cofacet
with the same filtration value as the edge.
The oldest cofacet then has this value as well
and, since edge values are distinct, forms an
apparent pair with the edge.
Such pairs have zero persistence, so their
paired triangles need not be identified for
the barcode.
If no such cofacet is found, the scan
identifies the oldest one, and we test
whether the pair is apparent, retaining
the cofacets if the column survives.
Apparent pairs of positive persistence are
reported without column reduction.
During reduction, the only possible apparent
pivot for a given low triangle is the column
of its youngest edge.
If this is a previously processed apparent
column, we check whether its oldest cofacet
is the current low, finding and caching it
by a scan if needed.

\textbf{Cost model.}
Following~\cite[\S2.1]{giunti2025expected},
we charge each column addition by the number
of nonzero entries in its source column,
since columns may grow during reduction.
For coboundary reduction, we also charge one
unit for each triangle cofacet examined when
detecting apparent pairs or looking up
their pivots. 
These searches require at most two scans
of the $m-2$ cofacets of each edge, giving
$O(m^3)$ examinations in total.
Enumerating the support of an apparent column
when adding it is covered by the addition cost.
We write $A$ for the number of additions
and $\tc$ for the sum of these charges,
the reduction cost.

\textbf{Scope of the comparison.}
Coboundary clearing needs only the minimum
spanning tree, whereas standard dimension-wise
clearing of $\partial_2$ uses
triangle--tetrahedron pairs from $\partial_3$.
Our bounds compare the specified algorithms
rather than establishing an intrinsic
complexity separation between persistent
homology and cohomology.

\section{The geometry of degree-one pivots}
\label{sec:general}
\label{ssec:ppl}

\textbf{Primary pivots.}
A pivot column of $\partial_2$ is
\emph{primary} if it requires no additions
and \emph{secondary} otherwise.
An edge \emph{carries} a pivot if it indexes
the low of that column.
We call an edge \emph{maximal} if it is the
longest edge of some triangle.
Equivalently, its lune contains an input
point, so it lies outside the relative
neighborhood graph (\cref{fig:dichotomy}).

\begin{lemma}[Primary Pivot Lemma]
\label{lem:ppl}
In Rips filtrations with distinct pairwise
distances, an edge carries a primary pivot
if and only if it is maximal.
For a maximal edge $e$, the pivot is the
unmodified boundary of the oldest triangle
$\sigma$ containing $e$, and $(e,\sigma)$
is an apparent pair.
\end{lemma}

\begin{proof}
Let $\sigma$ be the first triangle whose
longest edge is $e$.
Triangles containing $e$ whose longest
edge is not $e$ enter later, so $\sigma$
is the first triangle containing $e$.
No earlier boundary can contain $e$;
hence $\partial_2\sigma$ has low $e$
without additions.
As $e$ is the youngest edge of $\sigma$,
the pair is apparent.
Conversely, the low of an unmodified
triangle boundary is its longest edge.
\end{proof}

\subsection{The relative neighborhood graph}
\label{ssec:rng}

The \emph{relative neighborhood graph}
$\RNG(P)$ consists of the edges whose
lunes contain no input point~\cite{toussaint1980}.
Equivalently, an edge lies outside $\RNG(P)$
exactly when it is maximal.
By the Primary Pivot Lemma, these are
precisely the edges carrying primary
boundary pivots.
To identify the secondary pivots, it
remains to determine which edges carry
a pivot at all.

\begin{theorem}[Secondary pivots in Rips filtrations]
\label{thm:rng-count}
Let $P\subset\R^d$ have distinct pairwise distances,
and let $T$ be its minimum spanning tree.
In the dense Rips filtration, the edges
carrying secondary $\partial_2$ pivots
are exactly
\(E(\RNG(P))\setminus E(T)\).
Consequently, their number is
$|E(\RNG(P))|-(m-1)$.
\end{theorem}

\begin{figure}[tb]
\centering
\begin{tikzpicture}[x=0.95cm,y=0.95cm,pt/.style={circle,fill,inner sep=1.3pt}]
\coordinate (p0) at (2.31,1.86);
\coordinate (p1) at (4.02,2.33);
\coordinate (p2) at (6.12,0.40);
\coordinate (p3) at (5.20,3.77);
\coordinate (p4) at (4.99,1.89);
\coordinate (p5) at (5.62,2.77);
\coordinate (p6) at (0.29,1.53);
\coordinate (p7) at (2.65,0.81);
\coordinate (p8) at (0.38,3.29);
\coordinate (p9) at (2.15,4.05);
\coordinate (p10) at (1.32,0.99);
\coordinate (p11) at (6.34,3.75);
\coordinate (p12) at (1.79,3.05);
\coordinate (p13) at (4.97,0.52);
\coordinate (p14) at (3.81,3.98);
\coordinate (p15) at (3.80,0.11);
\foreach \a/\b in {1/3,1/7,1/15,5/11,6/12,7/10} \draw[cGrey, dashed, thin] (p\a)--(p\b);
\foreach \a/\b in {0/7,3/14,0/10,4/13,9/12,1/4,2/13,0/12,4/5,6/10,8/12,7/15,13/15,3/5,3/11} \draw[cTree, very thick] (p\a)--(p\b);
\foreach \a/\b in {0/1,1/14,6/8,9/14} \draw[cSub, very thick] (p\a)--(p\b);
\foreach \i in {0,...,15} \node[pt] at (p\i) {};
\end{tikzpicture}
\caption{\textbf{The relative neighborhood graph and secondary pivots.}
The \textcolor{cTree}{green} edges form the minimum spanning tree.
Together with the \textcolor{cSub}{blue} edges, they form the relative
neighborhood graph.
By \cref{thm:rng-count}, the blue edges carry exactly the
secondary Rips boundary pivots.
The dashed gray edges belong to $\Gab(P)\setminus\RNG(P)$
and will reappear in the \v{C}ech analysis.}
\label{fig:rng}
\end{figure}
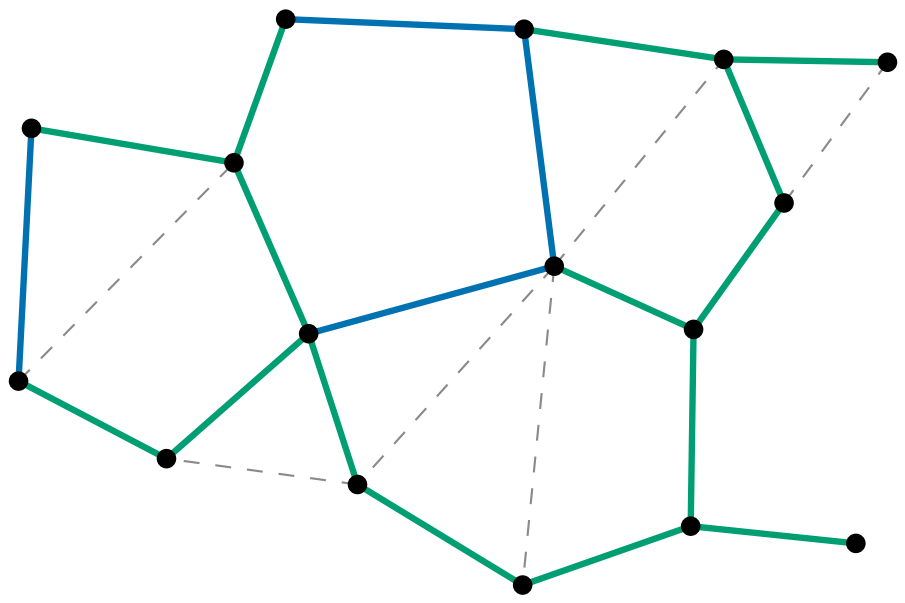

\begin{proof}
Every pivot column is a sum of triangle
boundaries and hence a cycle.
Its youngest edge must be positive, since
the remaining edges connect its endpoints
by an older path.
Thus no negative edge carries a pivot.

Triangle boundaries span the cycle space
of the complete graph on $P$, so
$\partial_2$ has rank $n_1-(m-1)$.
Reduction therefore produces exactly
$n_1-(m-1)$ pivots, with distinct lows.
Since there are equally many positive edges,
every positive edge carries a pivot.

The Primary Pivot Lemma identifies the
primary pivots with the edges outside
$\RNG(P)$.
Every minimum spanning tree edge belongs
to $\RNG(P)$: a point in its lune would
connect its endpoints by two shorter edges,
contradicting that the edge is negative.
Hence the secondary pivots are exactly the
positive edges of $\RNG(P)$, namely
$E(\RNG(P))\setminus E(T)$.
\end{proof}

\textbf{Geometric sparsity.}
The usefulness of this characterization
comes from the sparsity of $\RNG(P)$.
Two edges of $\RNG(P)$ incident to the same vertex
must make an angle greater than $60^\circ$;
otherwise, the endpoint of the shorter edge
would lie in the lune of the longer.
A packing argument then gives maximum degree
at most $3^d$, and hence $|E(\RNG(P))|=O_d(m)$.
In the plane, $\RNG(P)$ is planar and
triangle-free, so it has at most $2m-4$ edges
for $m\geq 3$.
Subtracting the $m-1$ tree edges as in
\cref{thm:rng-count} gives the following
corollary.

\begin{corollary}\label{cor:q1-r3}
The number of secondary $\partial_2$
pivots in a dense Rips filtration is
$O_d(m)$ in fixed dimension.
In the plane, it is at most $m-3$
for $m\geq 3$.
\end{corollary}

\subsection{Extension to \v{C}ech filtrations}
\label{ssec:cech}

\textbf{Exceptional edges.}
The Rips characterization relies on the fact
that the oldest triangle containing a maximal
edge has that edge as its longest edge.
This need not hold for \v{C}ech filtrations.
A non-acute triangle enters at half the
length of its longest edge, whereas an
acute triangle enters at its circumradius,
which is strictly larger.
Thus a triangle with longest edge $e$ may
enter after another triangle containing $e$
and a longer edge.
We call a maximal edge $e$ \emph{exceptional}
if its oldest triangle cofacet contains
a longer edge.

\begin{figure}[ht!]
\centering
\begin{tikzpicture}[scale=0.7]
\begin{scope}
  \clip (4,0) circle (4);
  \draw[gray!55,thin] (0,0) circle (4);
\end{scope}
\begin{scope}
  \clip (0,0) circle (4);
  \draw[gray!55,thin] (4,0) circle (4);
\end{scope}

\fill[blue!10] (2,0) circle (2);
\draw[blue!60!black] (2,0) circle (2);
\draw[blue!60!black]
  (2,0)--(0.586,-1.414);
\node[blue!60!black,anchor=west]
  at (1.15,-1.05)
  {$\tfrac{|ab|}{2}$};

\draw[densely dashdotted,red!70!black]
  (2,0.86) circle (2.177);

\draw[very thick] (0,0)--(4,0);
\draw[dashed]
  (0,0)--(2.6,1.2)--(4,0);
\draw[dotted,thick]
  (0,0)--(1.6,3.0)--(4,0);

\fill (0,0) circle (2pt)
  node[below left] {$a$};
\fill (4,0) circle (2pt)
  node[below right] {$b$};
\fill (2.6,1.2) circle (2pt)
  node[right] {$c_1$};
\fill (1.6,3.0) circle (2pt)
  node[above] {$c_2$};

\node[blue!60!black]
  at (2,-2.5) {$\mathrm{Diam}(a,b)$};
\node[gray!70!black]
  at (-0.9,2.6) {$L(a,b)$};
\node[red!70!black,anchor=west]
  at (4.1,2.3)
  {$r>\tfrac{|ab|}{2}$};
\end{tikzpicture}
\caption{\textbf{The lune and the diametral ball.}
A point $c_1$ in the closed diametral ball
of $ab$ gives a triangle whose \v{C}ech
value equals that of $ab$.
A point $c_2$ in the lune but outside
this ball gives an acute triangle whose
\v{C}ech value is larger, although $ab$
remains its longest edge.
Thus the lune condition alone does not
guarantee an equal-valued cofacet.}
\label{fig:lune}
\end{figure}
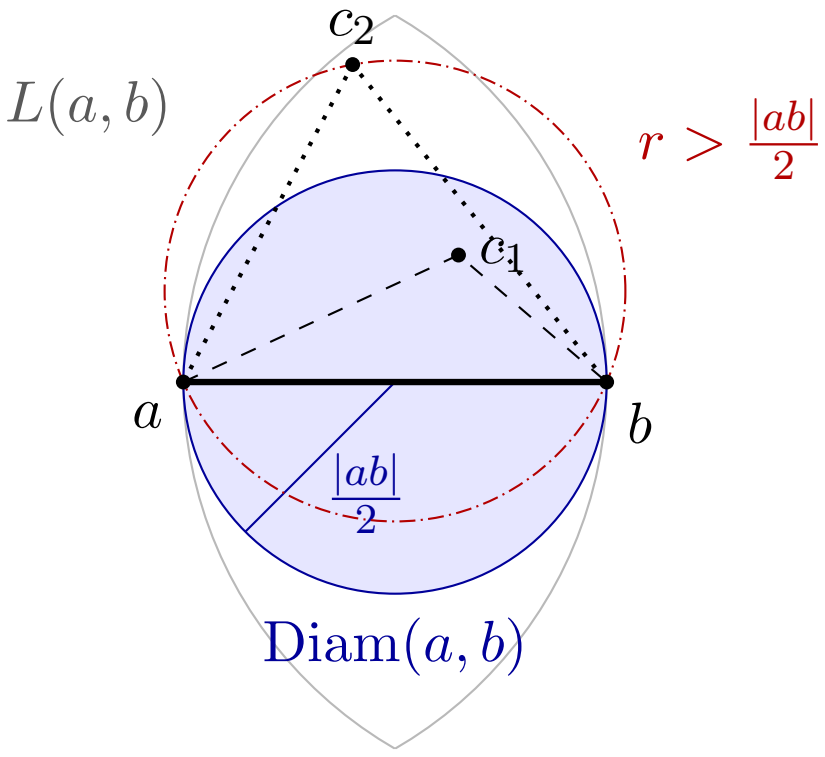

\textbf{The Gabriel graph.}
An exceptional edge cannot have another
input point in its closed diametral ball.
Indeed, if the closed ball with diameter
$ab$ contains another input point $c$,
then $abc$ enters the \v{C}ech filtration
at the same scale as $ab$.
The oldest triangle containing $ab$ must
therefore have $ab$ as its longest edge.
This motivates the \emph{Gabriel graph}
$\Gab(P)$, whose edges have closed diametral
balls containing no other input point.
Except for $a$ and $b$, the diametral ball
of $ab$ lies inside its lune (\cref{fig:lune}),
so $\RNG(P)\subseteq\Gab(P)$.
Thus every exceptional edge belongs to
$E(\Gab(P))\setminus E(\RNG(P))$.

\begin{theorem}[Secondary pivots in \v{C}ech filtrations]
\label{thm:cech-secondary}
Let $P\subset\R^d$ have distinct pairwise
distances, and $T$ be its minimum
spanning tree.
Every secondary boundary pivot in the
dense \v{C}ech filtration is carried by
an edge of
\(E(\Gab(P))\setminus E(T)\).
Consequently, there are at most
$|E(\Gab(P))|-(m-1)$ secondary pivots.
In the plane, this is at most $2m-5$
for $m\geq3$.
\end{theorem}

\begin{proof}
If $ab\notin E(\Gab(P))$, the preceding
observation shows that its oldest triangle
cofacet has $ab$ as its longest edge.
Since no older triangle contains $ab$,
its boundary is a primary pivot with low $ab$.
Hence every edge carrying a secondary pivot
belongs to $\Gab(P)$.
The pivot edges are still exactly the
positive edges, since the edge order and
cycle space are unchanged, so no edge of
$T$ carries a pivot.
As $T\subseteq\Gab(P)$, the first bound
follows.
Finally, the planar Gabriel graph has
at most $3m-6$ edges, giving the stated
planar bound.
\end{proof}

\subsection{Cost bounds for boundary reduction}
\label{ssec:wpivot-dim}

\textbf{An elementary bound.}
Each column addition strictly decreases
the low or makes the column zero.
Thus a triangle column requires at most
$n_1$ additions, and since there are $n_2$
triangle columns,
$A\leq n_1n_2=O(m^5)$.
As each source column has at most $n_1$
nonzero entries, the reduction cost is $O(m^7)$.
The sparsity of secondary pivots allows
us to improve this bound.

\begin{theorem}[Cost of boundary reduction]
\label{thm:wpivot-dim}
For a set of $m$ points in $\R^d$ with
distinct pairwise distances, boundary
reduction has cost $O_d(m^6)$ for the
dense Rips filtration and $O(m^6)$ for
the dense \v{C}ech filtration when $d=2$.
\end{theorem}

\begin{proof}
Every primary pivot is an unmodified
triangle boundary with exactly three
nonzero entries.
Additions using primary pivots therefore
contribute at most $3A=O(m^5)$.
Secondary pivots may be larger, but each
can be added at most once per triangle
column, since successive additions use
strictly decreasing lows.
Each secondary pivot is therefore used
at most $n_2$ times, at cost at most $n_1$
per addition.
With $r$ secondary pivots, the reduction cost
is thus
$\tc_{\partial}\leq 3A+rn_1n_2=O((1+r)m^5)$.
For Rips filtrations, $r=O_d(m)$ by
\cref{cor:q1-r3}, while for planar
\v{C}ech filtrations, $r=O(m)$ by
\cref{thm:cech-secondary}.
The stated bounds follow.
\end{proof}

\textbf{Consequences.}
The $\Theta(m^7)$ reduction cost
possible for arbitrary clique
filtrations~\cite{giunti2025expected}
is therefore impossible for Euclidean
Rips filtrations in fixed dimension
and for planar \v{C}ech filtrations.
The bound on the degree of $\RNG(P)$
also gives
\(\tc_{\partial}=O(m^5+3^dm^6)\),
with an implicit constant independent
of $d$.
Consequently, realizing
$\Omega(m^7)$ cost in Euclidean Rips
filtrations requires $d=\Omega(\log m)$.
On the other hand, every strict edge order
is realized by points in $\R^{m-1}$
(\cref{prop:realizable}), so no
dimension-independent $O(m^6)$ bound
is possible.

\section{The coboundary algorithm}
\label{sec:cohom}
\label{ssec:surviving}

\textbf{Surviving columns and their geometry.}
Clearing skips the coboundary columns
indexed by minimum spanning tree edges.
For Rips filtrations, apparent pairs allow
us to skip precisely the columns indexed
by maximal edges.
The surviving columns are therefore
indexed by the same edges that carry
secondary boundary pivots.

\begin{theorem}[One graph governs both algorithms]
\label{thm:onegraph}
Let $P\subset\R^d$ have distinct pairwise
distances, and let $T$ be its minimum
spanning tree.
Let $S$ denote the edges carrying secondary
boundary pivots, $C$ the edges indexing
surviving coboundary columns, and $X$ the
exceptional edges in the \v{C}ech filtration.
Then, for the dense filtrations,
\[
\begin{aligned}
\text{Rips:}\quad
&S=C=E(\RNG(P))\setminus E(T),\\
\text{\v{C}ech:}\quad
&S\subseteq C
=\bigl(E(\RNG(P))\setminus E(T)\bigr)
 \mathbin{\dot\cup}X
\subseteq E(\Gab(P))\setminus E(T).
\end{aligned}
\]
Consequently, both sets have size $O_d(m)$
for Rips filtrations and $O(m)$ for planar
\v{C}ech filtrations.
\end{theorem}

\begin{proof}
An apparent pair $(e,\sigma)$ gives a primary
boundary pivot: $e$ is the youngest edge
of $\sigma$, and no older triangle contains $e$.
An edge carrying a secondary pivot thus
forms no apparent pair and, being positive,
also survives clearing.
Hence $S\subseteq C$ in both filtrations.
For Rips filtrations, the Primary Pivot Lemma
identifies the edges forming apparent pairs
as precisely the maximal edges, so clearing
and apparent pairs leave exactly the edges
of $\RNG(P)$ outside $T$, which by
\cref{thm:rng-count} also carry the
secondary boundary pivots.

For \v{C}ech filtrations, a maximal edge
forms an apparent pair exactly when it is
not exceptional, while non-maximal edges
cannot form apparent pairs.
Since exceptional edges are maximal and
hence lie outside $T$, the surviving columns
are indexed by the non-tree edges of
$\RNG(P)$ together with the exceptional edges.
The union is disjoint, and the final inclusion
follows from $X\subseteq
E(\Gab(P))\setminus E(\RNG(P))$ and
$\RNG(P)\subseteq\Gab(P)$.
The size bounds follow from the sparsity
of the respective graphs.
\end{proof}

\textbf{Positive-length intervals.}
The same geometry determines which
edges give birth to degree-one classes
of positive persistence.
A positive edge $e$ gives a zero-length
interval exactly when it has a triangle
cofacet of the same filtration value.
Indeed, if such a cofacet exists, the oldest
one forms an apparent pair with $e$.
Otherwise, no triangle boundary available
at that scale contains $e$, so the class
cannot die immediately.
For Rips filtrations, such a cofacet exists
exactly when the lune of $e$ contains an
input point.
For \v{C}ech filtrations, it exists exactly
when the closed diametral ball contains
another input point, since this is the unique
ball of radius $|e|/2$ containing both endpoints.
The positive edges are precisely those
outside $T$, giving the following corollary.

\begin{corollary}[Positive-length bars]
\label{cor:positive-bars}
In a dense Rips filtration, the birth
edges of positive-length degree-one
intervals are exactly
\(E(\RNG(P))\setminus E(T)\).
For a dense \v{C}ech filtration, they
are exactly
\(E(\Gab(P))\setminus E(T)\).
Their numbers are therefore
$|E(\RNG(P))|-(m-1)$ and
$|E(\Gab(P))|-(m-1)$, respectively.
\end{corollary}

\textbf{Algorithmic and planar interpretations.}
In Rips filtrations, secondary pivots,
surviving coboundary columns, and
positive-length births thus correspond
to exactly the same edges.
In \v{C}ech filtrations, an apparent
pair may have positive persistence,
so a positive-length birth edge need
not index a surviving column.
In the plane, this common Rips count
also has a geometric interpretation:
since $\RNG(P)$ is connected and planar,
Euler's formula identifies it with the
number of bounded faces of $\RNG(P)$.
For a sufficiently small generic perturbation
of a $k\times k$ square grid, $\RNG(P)$ is
the grid graph, giving
$(k-1)^2=m-2\sqrt m+1$ such intervals.

\subsection{Cost bounds for coboundary reduction}
\label{ssec:cohom-cost}

\textbf{Surviving columns.}
Only surviving columns are explicitly
reduced, but apparent columns remain
available as unmodified pivots.
We bound the cost in terms of the number
$s$ of surviving columns.

\begin{theorem}[Cost of coboundary reduction]
\label{thm:cohom-cost}
For a dense Rips filtration of $m$ points
in $\R^d$ with distinct pairwise distances,
coboundary reduction performs $O_d(m^3)$
column additions at cost $O_d(m^5)$.
For dense planar \v{C}ech filtrations,
the corresponding bounds are $O(m^3)$
and $O(m^5)$.
For \v{C}ech filtrations in dimensions
$d\geq3$, they are $O(m^4)$ and $O(m^7)$.
\end{theorem}

\begin{proof}
Each pivot can be used at most once during
the reduction of a given column, since
successive additions use strictly decreasing
lows.
As only $s$ columns require reduction and
there are at most $n_1$ pivots, the number
of additions satisfies $A\leq sn_1=O(sm^2)$.

An apparent pivot is an unmodified edge
coboundary with $m-2$ nonzero entries,
so additions using these pivots contribute
$O(sm^3)$ to the cost.
At most $s$ pivots arise from reduced
surviving columns, each of which can be
used at most once per surviving column.
They therefore account for at most $s^2$
additions at cost at most $n_2=O(m^3)$ each.
Including the $O(m^3)$ cost of apparent-pair
detection and pivot lookups gives
$\tc=O((1+s+s^2)m^3)$.

By \cref{thm:onegraph}, $s=O_d(m)$ for
Rips filtrations and $s=O(m)$ for planar
\v{C}ech filtrations, giving the stated bounds.
For \v{C}ech filtrations in dimensions
$d\geq3$, the bound $s\leq n_1=O(m^2)$
gives $A=O(m^4)$ and $\tc=O(m^7)$.
\end{proof}

\section{Separation on the line}
\label{sec:line}

\textbf{Pivot structure.}
Let $P=\{x_0<\cdots<x_{m-1}\}\subset\R$
have distinct pairwise distances.
We label vertices in spatial order and
write $(i,j)$ for the edge $x_ix_j$.
On the line, the smallest enclosing ball
of a simplex is determined by its extreme
vertices, so the Rips and \v{C}ech filtrations
coincide.
The minimum spanning tree consists of
the consecutive edges $(i,i+1)$.
Every other edge $(i,j)$ is maximal,
since it is the longest edge of
$(i,i+1,j)$.
Thus every boundary pivot is primary,
and clearing and apparent pairs leave
no surviving coboundary columns.
Nevertheless, boundary reduction may
perform many additions when reducing
triangle columns to zero.

\begin{theorem}[Tight bounds on the line]
\label{thm:line-sep}
\label{thm:line-lb}
Let $P$ consist of $m$ spatially labeled points
on a line with distinct pairwise distances.
For any simplex-wise refinement of the dense
Rips or \v{C}ech filtration, both the number
of boundary additions and their cost
are $O(m^4)$, with tight bounds under
lexicographic refinement.
Coboundary reduction performs no additions
and has cost exactly $\binom{m}{3}$.
Thus the worst-case costs differ by a
factor of $\Theta(m)$.
\end{theorem}

\begin{figure}[ht!]
\centering
\begin{tikzpicture}[
  x=0.6cm,y=0.55cm,
  pt/.style={circle,fill,inner sep=1.1pt,black}
]
\def\arcd#1#2#3{%
  \draw[#3,thick]
  (#1,0) ..
  controls (#1,{0.42*(#2-#1)+0.1})
       and (#2,{0.42*(#2-#1)+0.1})
  .. (#2,0);
}

\foreach \sx/\sy/\lab in {
  0/0/{$C_0=\partial\sigma$},
  10/0/{$C_1$},
  0/-3.6/{$C_2$},
  10/-3.6/{$C_3$ (a cycle)}
}{
  \begin{scope}[shift={(\sx,\sy)}]
    \draw[black!40] (-0.3,0)--(8.3,0);
    \foreach \i in {0,...,8}
      \node[pt] at (\i,0) {};
    \foreach \i in {0,3,8}
      \node[below,font=\tiny] at (\i,0) {\i};
    \node[anchor=west,font=\scriptsize]
      at (-0.3,-0.95) {\lab};
  \end{scope}
}

\begin{scope}[shift={(0,0)}]
  \arcd{0}{3}{cAct}
  \arcd{3}{8}{cAct}
  \arcd{0}{8}{cMax}
\end{scope}

\begin{scope}[shift={(10,0)}]
  \arcd{0}{3}{cAct}
  \arcd{3}{8}{cAct}
  \arcd{0}{1}{cAct}
  \arcd{1}{8}{cMax}
\end{scope}

\begin{scope}[shift={(0,-3.6)}]
  \arcd{0}{3}{cAct}
  \arcd{3}{8}{cAct}
  \arcd{0}{1}{cAct}
  \arcd{1}{2}{cAct}
  \arcd{2}{8}{cMax}
\end{scope}

\begin{scope}[shift={(10,-3.6)}]
  \arcd{0}{3}{cAct}
  \arcd{0}{1}{cAct}
  \arcd{1}{2}{cAct}
  \arcd{2}{3}{cAct}
\end{scope}
\end{tikzpicture}
\caption{\textbf{Unwinding the boundary of
$\sigma=(0,3,8)$ on a line.}
Edges are drawn as arcs over
vertices $0,\ldots,8$.
The highlighted edge is the current
low. Each addition replaces the long
edge $(t,8)$ using the primary
pivot $\partial_2(t,t+1,8)$.
After three additions, the new chord
$(3,8)$ cancels the existing copy,
leaving the cycle on vertices
$0,1,2,3$.}
\label{fig:unwind}
\end{figure}
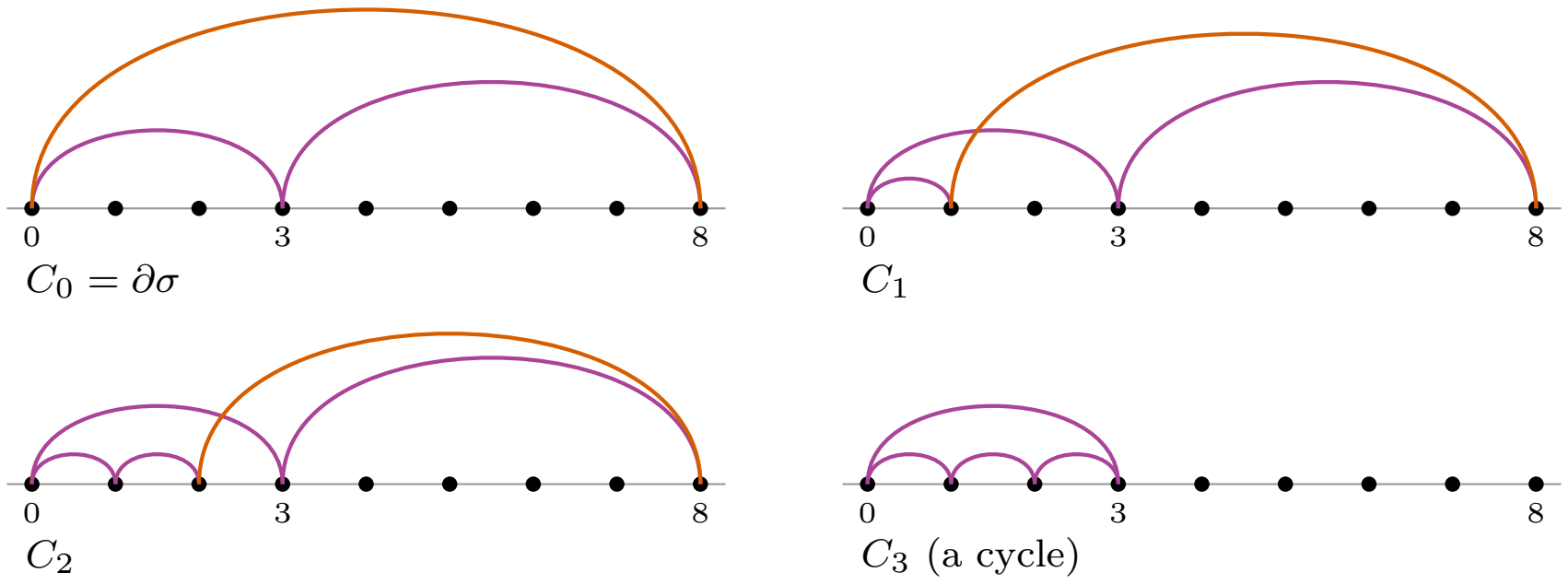

\begin{proof}
For an edge chain $C$, consider the potential
$\Psi(C)=\sum_{(i,j)\in C}(j-i-1)$.
The boundary of a triangle $(i,j,k)$,
where $i<j<k$, has initial potential
$2(k-i)-3$.
Every addition uses a primary pivot
$\partial_2(a,b,c)$, removing its low
$(a,c)$ and toggling the shorter edges
$(a,b)$ and $(b,c)$.
The removed edge contributes $c-a-1$
to the potential, whereas the two shorter
edges contribute at most $c-a-2$ in total.
Thus the potential decreases by at least one
with each addition.
Since it is nonnegative, each triangle
requires $O(m)$ additions.
There are $O(m^3)$ triangles and each
addition costs three, giving both boundary
upper bounds.

For the matching lower bounds, choose
$x_i=i+\varepsilon_i$ with generic
perturbations $0<\varepsilon_i<\tfrac14$,
and order triangles of equal filtration
value lexicographically.
Edges with smaller index differences
then have smaller filtration values,
and the primary pivot at $(a,c)$ is the
boundary of $(a,a+1,c)$.
Consider a triangle $\sigma=(a,b,c)$
with $\ell=b-a\geq2$ and $2\ell\leq c-a-1$.
We claim that after $t<\ell$ additions,
the active chain is
\[
C_t=(a,b)+(b,c)+(a+t,c)
+\sum_{r=0}^{t-1}(a+r,a+r+1).
\]
Indeed, this holds for $t=0$, and for $t<\ell$
the edge $(a+t,c)$ has a larger index
difference than any other edge in $C_t$.
It is therefore the current low, and adding
its primary pivot extends the path of
consecutive edges by one.
After $\ell$ additions, the newly introduced
edge $(b,c)$ cancels its existing copy
(\cref{fig:unwind}).
There are $\Theta(m^3)$ such triangles
with $\ell=\Theta(m)$: for example, take
$c-a$ between $m/2$ and $3m/4$ and
$b-a$ between $(c-a)/4$ and $(c-a)/3$.
Each requires $\Omega(m)$ additions,
giving $\Omega(m^4)$ additions and
cost.

For coboundary reduction, consecutive
edges are cleared and every other edge
forms an apparent pair.
Thus no column survives, and no additions
or pivot lookups are needed.
For a nonconsecutive edge $(i,j)$,
the apparent-pair test examines cofacets
$(i,j,k)$ in decreasing vertex-label order.
Those with $k>j$ have larger filtration
value than $(i,j)$, while the first
equal-valued cofacet occurs at $k=j-1$.
The test therefore examines exactly
$m-j$ cofacets.
Summing over nonconsecutive edges gives
$\tc=\sum_{j=2}^{m-1}(j-1)(m-j)=\binom{m}{3}$.
\end{proof}

\section{Separation on the polygon}
\label{sec:polygon}

\textbf{A single surviving column.}
The line construction has no surviving
coboundary columns.
We now obtain the same factor-$\Theta(m)$
separation in cost for a configuration
with one positive-length degree-one
interval, whose birth edge indexes the only
surviving column.
Reducing this column requires $\Theta(m^2)$
additions.

\textbf{Cyclic geometry.}
For odd $m\geq9$, let $P$ be a sufficiently
small generic perturbation of a regular
$m$-gon, with vertices labeled cyclically
by $\mathbb Z/m$.
Since $m$ is odd, every edge has a unique
representation $e=\{u,u+h\}$ with
$1\leq h\leq(m-1)/2$, taking indices
modulo $m$.
We call $h=\hop(e)$ the \emph{hop} of $e$
and write $A(e)$ for its short arc on the
circumscribed circle of the unperturbed polygon.
The perturbation ensures distinct pairwise
distances, with edges of smaller hop shorter.
The hop-one edges form the cycle
$Z=\sum_{i\in\mathbb Z/m}\{i,i+1\}$,
and we denote the last of these edges
in the filtration by $e_\circ$.

\begin{figure}[ht!]
\centering
\begin{tikzpicture}[
  scale=0.9,
  pt/.style={circle,fill,inner sep=1.2pt}
]
\begin{scope}
  \foreach \j in {0,...,14}
    \coordinate (q\j) at
      ({2*cos(78+24*\j)},
       {2*sin(78+24*\j)});
  \foreach \j in {0,...,14} {
    \pgfmathtruncatemacro\k{mod(\j+1,15)}
    \draw[cTree,thick] (q\j)--(q\k);
  }
  \draw[cSub,line width=2.2pt]
    (q0)--(q1);
  \foreach \j in {0,...,14}
    \node[pt] at (q\j) {};
  \node[font=\scriptsize,cSub,above left=-1pt]
    at (q1) {$p{+}1$};
  \node[font=\scriptsize,cSub,above right=-1pt]
    at (q0) {$p$};
  \node[font=\scriptsize,cSub]
    at (0,2.55) {$e_\circ$};
  \node[font=\small,align=center]
    at (0,-2.9)
    {\textbf{(a)} the hop-one cycle $Z$;\\
     $e_\circ$ closes it};
\end{scope}

\begin{scope}[shift={(5.6,0)}]
  \foreach \j in {0,...,14}
    \coordinate (q\j) at
      ({2*cos(78+24*\j)},
       {2*sin(78+24*\j)});
  \draw[black!20] (0,0) circle (2);
  \draw[cMax!35,line width=4pt]
    (78:2)
    arc[start angle=78,end angle=198,radius=2];
  \fill[cMax!20]
    (q0)--(q1)--(q5)--cycle;
  \draw[cMax!70!black]
    (q0)--(q1)--(q5);
  \draw[dashed,black!60]
    (q0)--(q3)--(q5);
  \draw[cMax,line width=1.6pt]
    (q0)--(q5);
  \foreach \j in {0,...,14}
    \node[pt] at (q\j) {};
  \node[font=\scriptsize,above right=-1pt]
    at (q0) {$u$};
  \node[font=\scriptsize,above left=-1pt]
    at (q1) {$u{+}1$};
  \node[font=\scriptsize,left=1pt]
    at (q5) {$u{+}h$};
  \node[font=\scriptsize,cMax!70!black]
    at (-0.5,0.45) {$e$};
  \node[font=\small,align=center]
    at (0,-2.9)
    {\textbf{(b)} short arc $A(e)$,
     wedge $W(e)$\\
     and another interior cofacet};
\end{scope}

\begin{scope}[shift={(0,-6.4)}]
  \foreach \j in {0,...,14}
    \coordinate (q\j) at
      ({2*cos(78+24*\j)},
       {2*sin(78+24*\j)});
  \draw[black!20] (0,0) circle (2);
  \fill[cSub!15]
    (q0)--(q4)--(q9)--cycle;
  \draw[cSub,line width=1.4pt]
    (q0)--(q4)--(q9)--cycle;
  \foreach \j in {0,...,14}
    \node[pt] at (q\j) {};
  \node[font=\small,align=center]
    at (0,-2.9)
    {\textbf{(c)} a spread triangle;\\
     arcs of $4$, $5$, and $6$ hops};
\end{scope}

\begin{scope}[shift={(5.6,-6.4)}]
  \foreach \j in {0,...,14}
    \coordinate (q\j) at
      ({2*cos(78+24*\j)},
       {2*sin(78+24*\j)});
  \foreach \j in {0,...,14} {
    \pgfmathtruncatemacro\k{mod(\j+1,15)}
    \draw[black!25] (q\j)--(q\k);
  }

  \foreach \h/\c in {2/25,3/55,4/90} {
    \foreach \i in {0,...,3} {
      \ifnum\i<\h
        \pgfmathtruncatemacro\u{mod(15-\i,15)}
        \pgfmathtruncatemacro\v{
          mod(15-\i+\h,15)}
        \draw[cMax!\c!white,line width=1.1pt]
          (q\u)--(q\v);
      \fi
    }
  }

  \draw[cSub,line width=2.2pt] (q0)--(q1);
  \draw[dotted,thick] (0,0)--(0,2);
  \fill[cSub] (0,2) circle (1.5pt);
  \node[font=\scriptsize]
    at (0,2.4) {$\gamma$};
  \foreach \j in {0,...,14}
    \node[pt] at (q\j) {};
  \node[font=\small,align=center]
    at (0,-2.9)
    {\textbf{(d)} $e_\circ$ (blue) and
     crossing\\ edges of hops $2,3,4$};
\end{scope}
\end{tikzpicture}
\caption{\textbf{The polygon construction.}
Illustrated for $m=15$ before generic perturbation.
\textbf{(a)}~The hop-one edges form the
cycle $Z$. The last such edge
$e_\circ=\{p,p+1\}$ closes the cycle.
\textbf{(b)}~An edge
$e=\{u,u+h\}$ with $h=5$ and its
short arc $A(e)$. The shaded
triangle is its wedge
$W(e)=\{u,u+1,u+h\}$; the dashed
triangle is another interior cofacet.
Both are arc triangles.
\textbf{(c)}~A spread triangle
partitions the circle into arcs
shorter than $m/2$.
\textbf{(d)}~A point $\gamma$ on the
short arc of $e_\circ$ lies on the short
arcs of exactly $h$ edges of each hop $h$;
these crossing edges are shown for
hops $2$, $3$, and $4$.
Their coboundaries are added in
increasing filtration order when
$\delta^1e_\circ$ is reduced
(\cref{thm:polygon-sep}).}
\label{fig:polygon-setup}
\end{figure}
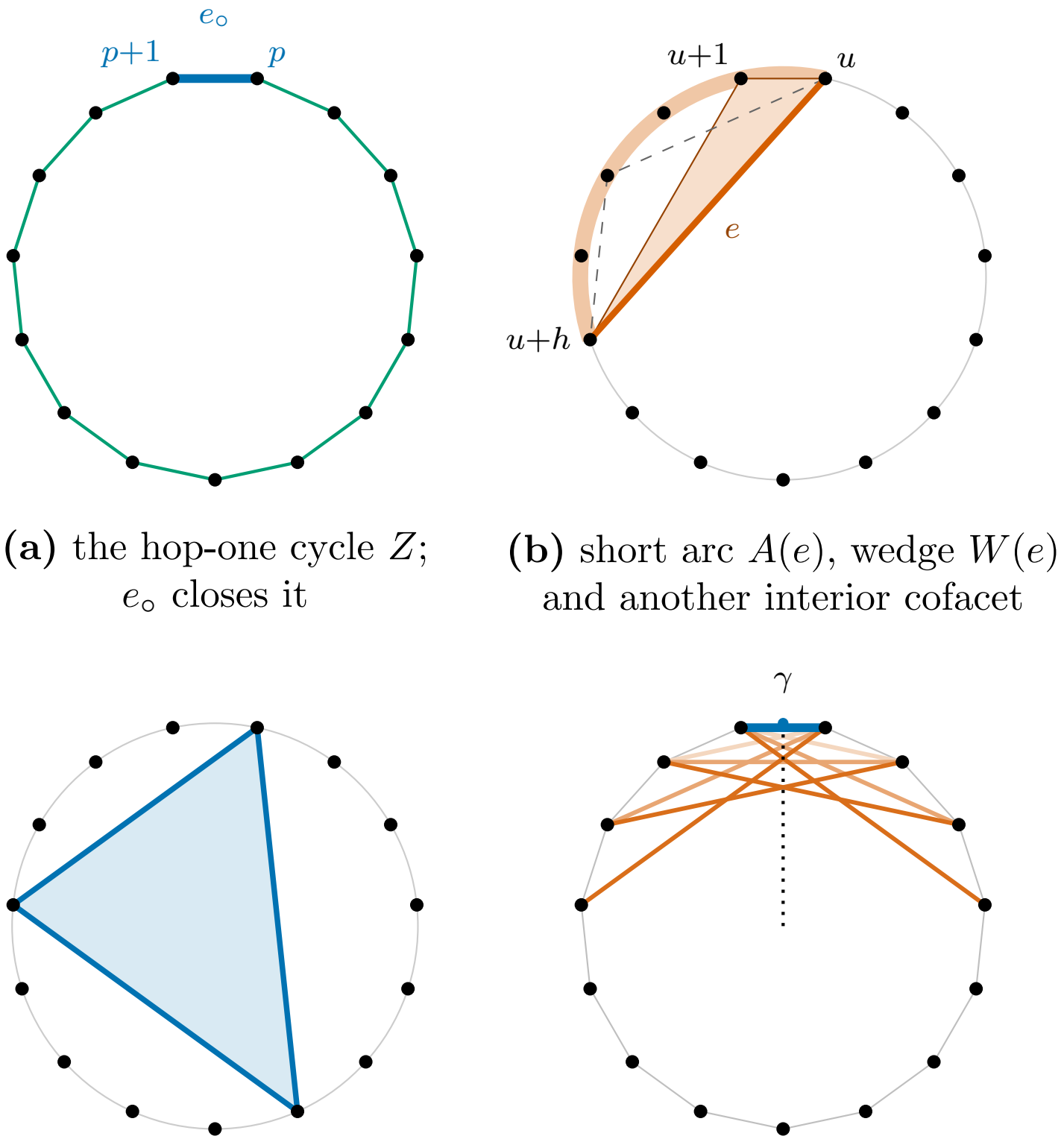

\textbf{Arc and spread triangles.}
A triangle cofacet of an edge $e$ is
\emph{interior} if its third vertex lies
in the interior of $A(e)$.
A triangle is an \emph{arc triangle} if
it is an interior cofacet of one of its
edges, and a \emph{spread triangle} otherwise.
In a spread triangle, the three cyclic
gaps equal the hops of its edges and
sum to $m$, so the longest edge has
hop at least $\lceil m/3\rceil$.
For an edge $e=\{u,u+h\}$ with $h\geq2$,
we call the interior cofacet
$W(e)=\{u,u+1,u+h\}$ its \emph{wedge}.
These notions are illustrated in
\cref{fig:polygon-setup}(a)--(c).

\textbf{Wedge refinement.}
To reproduce the unwinding 
mechanism of the line, 
we choose a refinement in 
which $W(e)$ is the 
oldest triangle containing $e$ 
for every edge of hop 
at least two. 
We call this a \emph{wedge 
refinement}. 
Every wedge $W(e)$ is obtuse with
longest edge $e$, so
$\filt(W(e))=\filt(e)$ in both filtrations.
No triangle containing $e$ has a smaller
filtration value.
Since edge filtration values are distinct,
we can simultaneously place each wedge
$W(e)$ first among the triangles of
value $\filt(e)$.
Thus wedge refinements exist.

\begin{theorem}[Reduction costs on the polygon]
\label{thm:polygon-sep}
For both the dense Rips and \v{C}ech
filtrations of $P$, the edge $e_\circ$
carries the unique secondary boundary pivot
and indexes the only surviving coboundary
column.
Under a wedge refinement, both the number
of boundary additions and their reduction cost
are $\Theta(m^4)$.
Under every simplex-wise refinement,
coboundary reduction performs $\Theta(m^2)$
additions with reduction cost $\Theta(m^3)$.
For the \v{C}ech filtration, the number of
coboundary additions is exactly $(m^2-9)/8$.
\end{theorem}

\begin{proof}
\textbf{Geometry and pivots.}
The first $m-1$ hop-one edges form the
minimum spanning tree, and $e_\circ$
closes the cycle $Z$.
No hop-one edge is the longest edge
of a triangle.
Every edge $e$ of hop at least two,
however, has a wedge of value $\filt(e)$
in both filtrations.
Hence every such edge belongs to an
apparent pair and carries a primary
boundary pivot.
The remaining positive edge $e_\circ$
therefore carries the unique secondary
pivot and indexes the only surviving
coboundary column.
The secondary pivot has low $e_\circ$,
so it is a nonzero cycle supported on
the hop-one edges and must be $Z$.

\textbf{Triangle geometry.}
For an arc triangle, the two shorter
edge hops sum to the longest hop.
For a spread triangle, the three hops
sum to $m$, so the longest hop is at
least $q=\lceil m/3\rceil$.
Arc triangles are obtuse and spread
triangles are acute in the regular polygon,
and these properties persist under
sufficiently small perturbations.
Before perturbation, spread triangles
have circumradius equal to that of the
polygon, while all edge and arc-triangle
filtration values are smaller.
This separation persists under perturbation,
so in the \v{C}ech filtration spread triangles
enter after all edges and arc triangles.

\textbf{Boundary upper bound.}
Under a wedge refinement, all primary
pivots are unmodified wedge boundaries.
As on the line, we use the potential
\[
\Psi(z)=\sum_{e\in z}(\hop(e)-1).
\]
The boundary of any triangle has
potential at most $m-3$.
Adding the wedge pivot at an edge of
hop $h\geq2$ removes that edge and
toggles edges of hops $1$ and $h-1$,
so the potential decreases by at least one.
Once the current low has hop one,
the working cycle must be $Z$, and at
most one further addition is possible.
Thus each triangle requires $O(m)$
additions, giving $O(m^4)$ overall.
Since wedge pivots have weight three
and the secondary pivot $Z$ has weight
$m$ and is used at most once per triangle,
the reduction cost is also $O(m^4)$.

\textbf{Boundary lower bound.}
Consider arc triangles
$\sigma=\{u,u+\ell,u+h\}$
with $2\leq \ell\leq h/2$ and
$h\leq(m-1)/2$.
As in the line construction
(\cref{fig:unwind}), after $t<\ell$
additions the edge $\{u+t,u+h\}$
is the current low, since its hop
$h-t$ exceeds both $\ell$ and $h-\ell$.
The first $\ell$ additions therefore use
successive wedge pivots.
There are $\Theta(m^3)$ such triangles
with $\ell=\Theta(m)$, giving
$\Omega(m^4)$ additions, each of
weight three.

\textbf{Coboundary reduction.}
Choose a point $\gamma$ in the interior
of $A(e_\circ)$, and call an edge $e$
\emph{crossing} if $\gamma\in A(e)$.
Exactly $h$ edges of each hop $h$
are crossing (\cref{fig:polygon-setup}(d)).
In an arc triangle, the short arc of
the longest edge is the union of the
short arcs of the two shorter edges.
Thus an arc triangle has either no
crossing edges or two, one of which
is its longest edge.
In a spread triangle, the three short
arcs partition the circle, so exactly
one edge is crossing.
Consequently, the cochain
$c_\gamma=\sum_{\gamma\in A(e)}e$
satisfies
$\delta^1c_\gamma=\sum_{\sigma\text{ spread}}\sigma$
and $\langle c_\gamma,Z\rangle=1$.

\textbf{Order of coboundary additions.}
List the crossing edges of hop at least
two in increasing filtration order as
$f_1,\dots,f_N$, retaining only those
of hop less than $q$ for Rips and all
of them for \v{C}ech.
In either case, $N=\Theta(m^2)$.
Each $f_r$ is younger than $e_\circ$,
so its apparent pivot $\delta^1f_r$
is available during reduction.
We claim that, independently of
the simplex-wise refinement, the first $N$
additions to $\delta^1e_\circ$ use
these pivots in the listed order.
After $t$ additions, the working column
is then $\delta^1c_t$, where
\(c_t=e_\circ+\sum_{r=1}^t f_r\).

\textbf{Excluding earlier triangles.}
Recall that the low 
of a coboundary column 
is the oldest triangle in 
its support. 
The claim holds for $t=0$.
Suppose it holds for some $t<N$.
An arc triangle in the support of
$\delta^1c_t$ has two crossing edges:
its longest edge $g$ and a shorter
edge $a$.
Since $c_t$ contains an initial segment
of the crossing edges, if $g$ belonged
to $c_t$, so would $a$, and the triangle
would cancel.
Thus $g$ is not yet in $c_t$, and
the triangle has filtration value
$\filt(g)\geq\filt(f_{t+1})$,
with equality only if $g=f_{t+1}$.
Spread triangles enter after $f_{t+1}$:
in Rips their longest hop is at least $q$,
and in \v{C}ech they follow all edges.

\textbf{Identifying the next pivot.}
Conversely, every cofacet of $f_{t+1}$
with value $\filt(f_{t+1})$ is an arc
triangle with longest edge $f_{t+1}$.
Its shorter crossing edge therefore
already belongs to $c_t$, so the triangle
lies in the support of $\delta^1c_t$.
Hence, independently of refinement,
the oldest triangle in the support is
the oldest cofacet of $f_{t+1}$, which
is the low of the apparent pivot
$\delta^1f_{t+1}$.
Adding this pivot yields
$\delta^1c_{t+1}$, completing the induction.

\textbf{Coboundary addition count.}
Both filtrations therefore require
$\Omega(m^2)$ additions.
Since only one column survives and
each pivot is used at most once,
there are at most $n_1=O(m^2)$ additions.
For \v{C}ech, the working column after
$N$ additions is $\delta^1c_\gamma$.
Its support consists of spread triangles,
whereas every apparent pivot has its
low at an arc triangle.
Thus no further addition is possible,
and the exact count is
\[N=\sum_{h=2}^{(m-1)/2}h=(m^2-9)/8.\]

\textbf{Coboundary cost.}
Every added pivot is an unmodified
apparent coboundary of weight $m-2$.
The additions thus cost $\Theta(m^3)$,
and apparent-pair tests and pivot
lookups contribute another $O(m^3)$.

\end{proof}
\section{Discussion and open problems}
\label{sec:open}

\textbf{Geometric sparsity and reduction cost.}
The relative neighborhood and Gabriel
graphs constrain the number of secondary
boundary pivots and surviving coboundary
columns.
Yet on the line, boundary reduction can
require $\Theta(m^4)$ additions without
any secondary pivots, and on the polygon,
a single surviving coboundary column
requires $\Theta(m^2)$ additions.
Both constructions yield a factor-$\Theta(m)$
separation in reduction cost.
Thus counting secondary pivots and surviving
columns captures only part of the reduction
complexity.

\textbf{Tight planar bounds.}
For planar Rips and \v{C}ech filtrations,
our worst-case cost bounds are
$\Omega(m^4)$ and $O(m^6)$ for boundary
reduction, and $\Omega(m^3)$ and $O(m^5)$
for coboundary reduction.
Are the lower bounds tight?
Our upper bounds allow both more additions
of unmodified pivots than occur in our
constructions and repeated use of large
reduced pivots.
Our lower-bound arguments do not rely
on the latter phenomenon.
Can planar geometry prevent such
expensive reuse or constrain the number
of additions more sharply?

\textbf{Dependence on refinement.}
On the line, the quartic boundary upper
bound holds under every
refinement, whereas the matching lower
bound uses lexicographic refinement.
Is there a collinear point family that
forces $\Omega(m^4)$ boundary cost
under every simplex-wise refinement?
For the perturbed polygons, the coboundary
bounds are independent of refinement.
The boundary lower bound uses the wedge
refinement, but for \v{C}ech the upper
bound holds under every refinement:
each primary pivot comes from an arc
triangle and decreases the hop potential.
For Rips, spread triangles can supply
primary pivots, so this argument fails.
Can other refinements yield subquartic
boundary costs for the polygon construction,
or superquartic costs for Rips?

\textbf{Further directions.}
Can our geometric characterizations
yield bounds on expected reduction costs
for Euclidean point sets, extending work
on average-case boundary reduction
\cite{giunti2022average,giunti2025expected}?
In higher homological degrees, what
geometric structures play the role of
the relative neighborhood and Gabriel
graphs?

\bibliographystyle{abbrv}
\bibliography{references}

\section*{AI Statement}
The authors used a large language model as an assistant while preparing this paper. It was used to help draft and restructure proofs, to check statements for errors and gaps, and to suggest improvements to the exposition and figures. All definitions, theorems, and proofs were verified by the authors, who take full responsibility for the content of the paper.
\newpage
\appendix

\section{Realizability of edge orders}
\label{app:realize}

Every ordering of the edges of a complete
graph can be realized by a Euclidean Rips
filtration, provided the ambient dimension
may grow with $m$.

\begin{proposition}[Realizability as a Rips filtration]
\label{prop:realizable}
For every $m\geq3$ and every
linear order
\[
e_1\prec\cdots\prec e_{n_1}
\]
on the edges of $K_m$, there are
$m$ affinely independent points
in $\R^{m-1}$ with pairwise
distances increasing in exactly
this order.
\end{proposition}

\begin{proof}
Prescribe squared distances
\[
s_{e_k}=1+\varepsilon\frac{k}{n_1},
\qquad 1\leq k\leq n_1,
\]
where $\varepsilon>0$ will be
chosen sufficiently small.

Take vertex $m$ as the origin.
For the other $m-1$ vertices,
consider the Gram matrix
\[
G_{ij}
=\frac{s_{im}+s_{jm}-s_{ij}}2,
\qquad 1\leq i,j<m,
\]
where $s_{ii}=0$.
When $\varepsilon=0$, all
off-diagonal squared distances
are $1$, and
\[
G_0=\frac12(I+J),
\]
where $J$ is the all-ones matrix.
This matrix is positive definite.
Consequently, $G$ remains positive
definite for sufficiently small
$\varepsilon>0$.

There therefore exist linearly
independent vectors
$x_1,\ldots,x_{m-1}\in\R^{m-1}$
with Gram matrix $G$.
Set $x_m=0$.
By construction,
\[
\|x_i-x_j\|^2=s_{ij}
\]
for every pair of vertices.
Thus the points are affinely
independent and their edge
lengths are distinct and ordered
as prescribed.
\end{proof}

Since a Rips simplex enters at
the filtration value of its longest
edge, the construction realizes
every clique filtration specified
by a strict edge order.
Any simplex-wise refinement can
subsequently be imposed.
In particular, the edge order and
the cost-producing simplex-wise
refinement of the clique construction
in~\cite{giunti2025expected}
can be realized in $\R^{m-1}$.

\end{document}